\documentclass[11pt,a4paper]{article}
\usepackage[T1]{fontenc}
\usepackage[utf8]{inputenc}
\usepackage{lmodern,amsmath,amssymb,mathtools,bm,graphicx,booktabs,array,tabularx}
\usepackage[margin=25mm]{geometry}
\usepackage[numbers,sort&compress]{natbib}
\usepackage[hidelinks,hypertexnames=false]{hyperref}
\usepackage{microtype}
\allowdisplaybreaks
\title{Boundary-controlled topological mobility in glass thermal transport}
\author{Caroline Gorham Holden$^{1,*}$ \and Ahmed Farag Ali$^{2,3}$}
\date{11 December 2026}
\begin{document}
\maketitle
\begin{center}\small
$^1$Independent Researcher, Denver, CO, United States of America\\
$^2$Essex County College, 303 University Ave, Newark, NJ 07102, United States of America\\
$^3$Department of Physics, Faculty of Science, Benha University, 13518 Benha, Egypt\\
$^*$Corresponding author: \href{mailto:caroling@alumni.cmu.edu}{caroling@alumni.cmu.edu}\\
\href{mailto:aali29@essex.edu}{aali29@essex.edu}
\end{center}
\begin{abstract}
We formulate the transport consequence of a quaternionic orientational-defect theory as a bounded topological mobility factor multiplying an independently defined vibrational baseline. Starting from the heat-current Kubo formula, we keep the heat current in the Wigner/Peierls/rWTE/Allen--Feldman sector. The quaternionic defect sector enters only through a conditional average over slow defect configurations that can gate the connectivity of those vibrational modes when defect worldsheets are constrained by internal or external boundaries. The companion Gibbs theory supplies the two-field landscape, the defect correlation length, and the rearrangement barrier $\sigma _{\mathrm{ws}}$, the same quantity that freezes the orientational holonomy there. Here those quantities are converted into an endpoint-free spanning scale $\Delta _{\mathrm{eff}}$, while an endpoint binding scale $E_{\mathrm{end}}$ is introduced as a boundary-specific transport parameter rather than as a bulk Gibbs coefficient. The nested double exponential is therefore a conditional low-temperature endpoint-bound limit, not a universal law of glass transport. The multiplicative mobility factor is obtained below only after a coarse-grained separation-of-scales reduction of the Kubo correlator over slow defect configurations; outside that limit it should be treated as an ansatz to be tested. The orientational sector has its own relaxation spectrum: a libron with a crystal-field gap and a phase-relaxation rate $1/\tau_\xi$ set by fluctuating disclinations, which reduces to the k-gap dispersion of the displacement-field theory only in the weak-pinning limit and is absent altogether on the frozen glass side. Near the quantum crystal--glass transition, rotor fluctuations can renormalize barriers and broaden crossovers, so the endpoint-bound asymptote should not be overfit. Existing data are used as constraints rather than proof: silica provides the endpoint-free smooth reference baseline, while published cyclohexanol Glassy I provides an as-prepared orientational-glass baseline. A definitive experiment compares same-chemistry plastic-crystal or orientational-solid specimens with smooth/large-grain and rough/internal-boundary-rich microstructures, while separately controlling porosity, phase purity, oxygen contamination, and impurity segregation.
\end{abstract}
\par

\begin{center}\footnotesize Published in \textit{J. Phys.: Condens. Matter} \textbf{38} (2026) 495704.\\
\href{https://doi.org/10.1088/1361-648X/aec4b1}{doi:10.1088/1361-648X/aec4b1}.\\
Copyright 2026 The Authors. Published by IOP Publishing Ltd. This reconstructed manuscript is distributed under the \href{https://creativecommons.org/licenses/by/4.0/}{CC BY 4.0 license}.\end{center}

The ambition of this manuscript is limited: to express the transport consequence of the two-field Gibbs theory \cite{ref2} based on the established quaternionic orientational-order framework \cite{ref1}. It does not purport to be an alternative theory of glass heat conduction. The conventional heat-current sector is already captured by Green--Kubo \cite{ref3}, Peierls--Boltzmann, Wigner/rWTE, and Allen--Feldman-type theories \cite{ref7,ref8,ref9,ref10}. The quaternionic sector can contribute uniquely only as an explicit mobility or connectivity barrier not already embodied in those vibrational theories.

This paper takes the framework of the companion thermodynamic paper \cite{ref2} as given: the orientational manifold, the holonomy charge, the frozen order parameter $\Phi $, and the two quantities $\xi _{\mathrm{def}}$ and $\sigma _{\mathrm{ws}}$. From them it derives the relaxation spectrum of the orientational sector and the transport consequence, a bounded mobility factor on a vibrational baseline that is defined independently. The relation to displacement-field topology and to two-order-parameter models is discussed in the companion paper and only cross-referenced here.

This caution is especially important in light of recent work by Simoncelli and co-workers on silica. In their Wigner/rWTE treatment, ballistic particle-like propagation and wave-like tunneling contributions in amorphous silica can partially offset one another and produce nearly temperature-invariant heat conduction within the crystal--glass family studied there \cite{ref11}. The present theory should therefore be read as a topology-controlled modulation of the Wigner/Allen--Feldman sector, not as a rival diffusion mechanism or as an improvement on the rWTE baseline itself.

A topological bottleneck appears only when internal or external boundaries in the frozen-holonomy glass physically constrain the relevant defect worldsheets. Disclination worldsheets are not diffusons. They are slow defect configurations that can hinder the connectivity of the above-plateau diffuson channel. A disclination line in three spatial dimensions traces a sheet in Euclidean spacetime, so a generic spanning event carries a barrier, an entropy, and possibly endpoint terms; the barrier is the cost of rerouting the frozen holonomy, not an equilibrium line tension, which in a proliferated phase is non-positive \cite{ref2}. Its effective area is set by the defect correlation length, the active boundary geometry, and the network topology within the sample; it is not automatically the area of the entire specimen.

Accordingly, the physical process is separated into two sectors. The ordinary vibrational sector carries heat. The slower topological sector gates the connectivity of vibrational modes only when internal or external orientational boundaries anchor the relevant worldsheet endpoints. Endpoint binding matters only under those boundary conditions. This ordering prevents the topological sector from being mistaken for a new heat current; it is a conditional mobility or connectivity factor.

For reference, the endpoint-bound mobility factor derived below is

\begin{equation}
M_{\rm top}(T)=\exp\left[-\frac{\Delta_{\rm eff}}{k_BT}\left\{\exp\left(\frac{E_{\rm end}}{2k_BT}\right)-1\right\}\right].
\tag{1}\label{eq:1}
\end{equation}

Here $\Delta _{\mathrm{eff}}$ is the endpoint-free spanning scale obtained by translating the companion Gibbs landscape \cite{ref2} into a worldsheet barrier, and $E_{\mathrm{end}}$ is the energy required to liberate a bound endpoint pair at an external or internal boundary. When $E_{\mathrm{end}}=0$, the normalization gives $M_{\mathrm{top}}=1$, corresponding to the endpoint-free reference.

This normalization has already divided out the endpoint-free rare-event probability. Boundary-spanning worldsheets may still occur in the reference sample, but the measurable topological signal is the excess suppression relative to that smooth reference. The convention therefore sets homogeneous network glasses equal to their Wigner/Allen--Feldman baselines, while endpoint-bound cases acquire an additional multiplicative suppression. The analogy to Vinokur's superinsulator theory is limited to the structure of the rare event: a transport probability is controlled by a fluctuation variance that is itself exponentially suppressed \cite{ref12}.

\section{Kubo formula and sector decomposition}

We start from the exact linear-response expression for thermal conductivity,

\begin{equation}
\kappa_{ij}=\frac{1}{k_BT^2V}\int_0^\infty dt\,\langle J_i^Q(t)J_j^Q(0)\rangle,
\tag{2}\label{eq:2}
\end{equation}

where $J^{Q}_{i}$ is the heat current. A useful way to state the coarse graining is to condition the heat-current correlator on a slow defect configuration $\Sigma $. Formally one may write

\begin{equation}
\langle J_i^Q(t)J_j^Q(0)\rangle=\int\mathcal D\Sigma\,P[\Sigma]\,\langle J_i^Q(t)J_j^Q(0)\rangle_\Sigma.
\tag{3}\label{eq:3}
\end{equation}

The multiplicative mobility factor follows only under a restricted separation of scales: the defect configurations are slow compared with the vibrational relaxation time, the main effect of $\Sigma $ is to change connectivity rather than to create a new heat current, and the remaining vibrational correlator is close to the endpoint-free Wigner/Allen--Feldman baseline. This is the transport analogue of a projection or conditional-average reduction of linear response, not an additional microscopic carrier channel \cite{ref4}.

The conditional average over slow defect configurations, equation~\eqref{eq:3}, is not new in structure. Feng et al use the same reduction for energy transport suppressed by heavy gauge fluxes \cite{ref26}, and Rammal et al for charge transport suppressed by slow bosons \cite{ref27}: a slow sector is treated as static disorder for fast carriers once the scales separate. Here the slow sector is the frozen holonomy of the companion paper, which for anything that propagates on the motif network is a static non-abelian flux disorder. The carriers are classical diffusons, not quantum particles, and the gate acts on connectivity, not interference.

The conventional vibrational part of this correlator is described by Wigner, Peierls, and Allen-- Feldman-type theories. Above the plateau, its glassy contribution can be written schematically as a spectral diffuson conductivity,

\begin{equation}
\kappa_{\rm diff}(T,P)=\int_0^\infty d\omega\,C(\omega,T)D_{\rm diff}(\omega,T,P)
\tag{4}\label{eq:4}
\end{equation}

where $C(\omega ,T)$ is the modal heat capacity and $D_{\mathrm{diff}}$ is the disorder-broadened diffusivity or Wigner/Allen--Feldman mode-coupling contribution. In this notation $C(\omega ,T)$ includes the vibrational density of states. If one uses a per-mode heat capacity $c(\omega ,T)$ instead, equation~\eqref{eq:4} should be read with the replacement $C(\omega ,T)\to g(\omega )c(\omega ,T)$. The topological sector is not introduced as a second population of heat-carrying diffusons and is not assigned an independent heat current. Instead, after coarse-graining over slow defect configurations, it renormalizes the accessibility of these vibrational modes through a spectral mobility factor:

\begin{equation}
\kappa(T,P)=\kappa_{\rm low}(T,P)+\int_0^\infty d\omega\,C(\omega,T)D_{\rm diff}(\omega,T,P)M_{\rm top}(\omega,T,P).
\tag{5}\label{eq:5}
\end{equation}

Here $\kappa _{\mathrm{low}}$ contains tunneling states, soft modes, and any long-wavelength propagon contribution relevant below and through the plateau. The factor 0 $\leq M_{\mathrm{top}}(\omega ,T,P)\leq1$ is the topological mobility or connectivity factor supplied by the quaternionic defect sector. The chain is: equation~\eqref{eq:2} is exact; equation~\eqref{eq:3} is an exact rewrite; equation~\eqref{eq:4} is the baseline; equation~\eqref{eq:5} is the ansatz, and it follows from equation~\eqref{eq:3} under the three conditions stated above it. Everything tested in this paper descends from equation~\eqref{eq:5}.

The inequality is not imposed as a new conservation law. It is a statement about the chosen normalization: the reference specimen is taken to be the least constrained endpoint-free sample of the same chemistry and phase. A boundary-modified specimen can then only reduce, or leave unchanged, the accessible connected fraction of the same baseline diffuson sector. If a microstructure enhances transport, for example by changing density, phase purity, or elastic stiffness, that effect belongs in the baseline rather than in $M_{\mathrm{top}}$.

For the data comparisons in this manuscript we use the controlled scalar reduction

\begin{equation}
\kappa(T,P)\simeq\kappa_{\rm low}(T,P)+M_{\rm top}(T,P)\kappa_{\rm diff}(T,P),
\tag{6}\label{eq:6}
\end{equation}

which adds a fourth condition and is appropriate only when endpoint binding acts as a broad low-frequency bottleneck, so that $M_{\mathrm{top}}(\omega ,T,P)$ is approximately constant over the diffuson band that dominates the measured temperature range. If endpoint effects are strongly frequency selective, equation~\eqref{eq:5}, not equation~\eqref{eq:6}, is the correct comparison with experiment.

Thus the topological factor is a gate, not a carrier. In the absence of a bottleneck, $M_{\mathrm{top}}(\omega ,T,P)\to1$ and the conductivity reduces to the conventional Wigner/Allen--Feldman result. If a worldsheet bottleneck exists but endpoints are unbound, the correction is ordinary activated behavior. The endpoint-bound form in equation~\eqref{eq:1} appears only when endpoint binding suppresses the relevant boundary fluctuation variance.

This rare-event treatment is motivated by the restricted mobility of rotational defects. In elasticity-- fracton dualities \cite{ref5}, disclinations are fracton-like: moving one generally requires creating or rearranging dislocations. In an amorphous solid, `dislocation' should be read in the coarse-grained elastic sense---a torsional/translational mismatch or defect dipole in a locally ordered elastic patch---not as a crystallographic line defect requiring long-range periodicity. We use this as a physical guide, not as a universal theorem for all molecular glasses.

\section{From the Gibbs functional to a worldsheet barrier}

The companion thermodynamic manuscript \cite{ref2} defines an orientational coherence field $\rho $ and the frozen-holonomy order parameter $\Phi $, the Edwards--Anderson amplitude of the disclination holonomy, with Gibbs density $V(\rho ,\Phi )$. In the glass basin the equilibrium point is $(0,\Phi_G)$. The defect correlation length is

\begin{equation}
\xi_{\rm def}^2=\frac{K_\Phi}{\left.\partial^2V/\partial\Phi^2\right|_{(0,\Phi_G)}}.
\tag{7}\label{eq:7}
\end{equation}

Here $K_{\Phi }$ is the positive gradient stiffness multiplying $(\nabla \Phi )^{2}/$2 in the companion Gibbs functional \cite{ref2}; it penalizes spatial variation of the frozen field and is not an additional transport fitting parameter. The rearrangement barrier $\sigma _{\mathrm{ws}}$ is the minimum domain-wall action per unit area connecting the glass basin to the relevant saddle on the $\rho $ side:

\begin{equation}
\sigma_{\rm ws}=\min_\Gamma\int_\Gamma d\ell\,\sqrt{2K_{\rm eff}(\ell)[V(\ell)-V(0,\Phi_G)]}.
\tag{8}\label{eq:8}
\end{equation}

Here $\Gamma $ is a path in the $(\rho ,\Phi )$ plane and $K_{\mathrm{eff}}$ is the stiffness projected onto that path. This equation is the mathematical bridge between the thermodynamic and transport descriptions. The bulk saddle scale and the boundary-spanning barrier are not identical objects. The conversion occurs through the domain-wall action. $\sigma _{\mathrm{ws}}$ is not the equilibrium tension of a disclination line, which is non-positive in a proliferated phase; it is the cost of the transient coherent sheet that must be nucleated to re-route the frozen holonomy, the dual object, exactly as the electric string of a superinsulator carries tension while the condensed vortices do not \cite{ref14}. The same $\sigma _{\mathrm{ws}}A^{*}$ sets the unfreezing rate of $\Phi $ in the companion paper.

For a critical worldsheet of effective area $A^{*}$ and configurational entropy $S_{\mathrm{ws}}$, the activation free energy is

\begin{equation}
F_{\rm ws}^{\ddagger}(T,P)=\sigma_{\rm ws}(T,P)A^*(T,P)-TS_{\rm ws}(T,P).
\tag{9}\label{eq:9}
\end{equation}

Pressure and the nonthermal parameter $g=U/J$ enter through the Gibbs parameters in $V$, the stiffness $K_{\Phi }$, and the endpoint or boundary condition that sets $A^{*}$.

The area $A^{*}$ is therefore a geometry-dependent coarse-grained quantity, not a universal sample area. Two limiting estimates are useful:

\begin{equation}
A^*\sim\begin{cases}c_2\xi_{\rm def}^2,&\text{local boundary patch,}\\c_1\xi_{\rm def}L_b,&\text{channel of boundary length }L_b,\end{cases}
\tag{10}\label{eq:10}
\end{equation}

where $c_{1}$ and $c_{2}$ are dimensionless shape factors. A macroscopic area should be used only if the experiment actually forces a coherent boundary-spanning defect sheet over that area. This distinction is important because otherwise the activation barrier would be artificially inflated by geometry rather than by physics.

\subsection{Quantum-fluctuation regime near \texorpdfstring{$g_c$}{gc}}

The Gibbs-to-worldsheet bridge is asymptotic. It is most controlled when the system is already on a well-defined side of the crystal--glass competition and the defect sector can be treated as a localized or dilute worldsheet ensemble. In the immediate vicinity of the nonthermal transition controlled by $g=U/J$, near the critical point $g_{c}\sim $1, quantum rotor fluctuations in imaginary time become part of the transport problem. They soften the curvature of the glass basin, increase $\xi _{\mathrm{def}}$, and renormalize the worldsheet barrier. At zero temperature, the simplest continuous-transition scaling form introduces a defect correlation length and a correlation time,

\begin{equation}
\begin{aligned}\xi_{\rm def}&\sim|g-g_c|^{-\nu},\\\tau_\xi&=\tau_0(\xi_{\rm def}/\xi_0)^z,\\ k_BT_q&\equiv\hbar/\tau_\xi.\end{aligned}
\tag{11}\label{eq:11}
\end{equation}

Here $\nu $ is the correlation-length exponent and $z$ is the dynamical exponent of the rotor-defect theory. The quantity $\tau_\xi$ is the relaxation time of a correlated defect region of size $\xi_{\rm def}$, $\tau_0$ and $\xi_0$ are microscopic reference scales, and $T_{q}$ is the crossover temperature below which the finite correlation time matters. The special case $z=1$ corresponds to a linear-dispersion acoustic/orientational mode, $\omega \simeq vk$. In that case $\tau _{\xi }\simeq \xi _{\mathrm{def}}/v$, where $v$ is the relevant mode velocity. This is not an additional assumption used in the fits. When $T$ is comparable to or larger than $T_{q}$, transport samples a quantum-critical crossover rather than

\begin{table}[htbp]\centering\small
\caption{Time scales.}\label{tab:1}
\begin{tabularx}{\linewidth}{@{}lXX@{}}\toprule
 & What it is & Role\\\midrule
$\tau_{\rm vib}$ & diffuson lifetime (baseline) & the gated quantity\\
$\tau_\xi$ & correlation time of the fluctuating defect field & orientational phase relaxation; dephases librons\\
$1/\Gamma_{\rm ws}$ & re-routing time of the frozen holonomy & unfreezing of $\Phi$; macroscopic relaxation\\\bottomrule
\end{tabularx}\end{table}

a fixed-barrier activation process. Schematically, after introducing a microscopic energy scale $E_{0}$ to make the scaling variable dimensionless,

\begin{equation}
M_{\rm top}=\mathcal M\left(\frac{g-g_c}{(k_BT/E_0)^{1/(\nu z)}},\frac{E_{\rm end}}{k_BT},\frac{\hbar\omega}{k_BT}\right).
\tag{12}\label{eq:12}
\end{equation}

In this form, the endpoint-free barrier is replaced by a crossover quantity $\Delta ^{R}_{\mathrm{eff}}(T,P,g)$ that softens as $g\to g_{c}$. The endpoint-bound expression is recovered only outside this fan. No exponent is fitted here; this scaling form is a warning against overfitting near-critical data. In that regime the observable conductivity can interpolate between coherent crystal-like transport, Wigner/diffuson transport in a smooth amorphous network, and localized boundary-pinned transport. The practical consequence is conservative: the nested law is an asymptotic diagnostic of the endpoint-bound side, while smooth glasses and near-critical materials may instead show rWTE-like transport or broadened crossover behavior.

\section{Relaxation and the orientational spectrum}

Three time scales enter, and they are not interchangeable (table~\ref{tab:1}). $\tau _{\mathrm{vib}}$ is the lifetime of a diffuson-band packet, set by the baseline; it is what gets gated. $\tau _{\xi }$ is the correlation time of the fluctuating part of the defect field, equation~\eqref{eq:11}; classically it is the time in which a fluctuating line segment crosses a loop of size $\xi _{\mathrm{def}}$, 1$/\tau _{\xi }\sim u_{\mathrm{line}}/\xi _{\mathrm{def}}$, and with $u_{\mathrm{line}}$ set by the orientational mode velocity $v$ this is the $z=1$ statement $\tau _{\xi }\simeq \xi _{\mathrm{def}}/v$ already made. $1/\Gamma_{\rm ws}$ is the time to re-route the frozen part, where $\Gamma_{\rm ws}$ is the activated rate defined in section 4, equation~\eqref{eq:15}, evaluated with the absolute barrier; it is the time on which $\Phi $ unfreezes. On the glass side $\tau _{\mathrm{vib}}\ll \tau _{\xi }\ll1/\Gamma _{\mathrm{ws}}$. The Maxwell time $\eta /G_{\infty }$ is none of these, and we agree with Baggioli, Landry and Zaccone that it is not the time that enters a k-gap either \cite{ref23}. The $\alpha $-relaxation time is not identified with any single one; in the glass it is closest to $1/\Gamma_{\rm ws}$.

Baggioli, Landry and Zaccone derive a finite-wave-vector onset of transverse modes, $\omega^2=c_T^2k^2-1/(4\tau^2)$, from the relaxation of the displacement field \cite{ref23}. For the translational transverse sector this theory adds nothing to that result and defers to it. The orientational sector is different, and it is the sector their Goldstone counting excludes. Expanding the stiffness term $\frac{K_q}{2}\rho^2\operatorname{Tr}[(\nabla q)^\dagger\nabla q]$ of the companion functional about a uniform orientation, $q=q_0\exp(\frac i2\boldsymbol\theta\cdot\boldsymbol\sigma)$, gives $\frac{K_q\rho^2}{4}|\nabla\boldsymbol\theta|^2$; with rotor inertia $I$ and a crystal-field pinning $\frac{K_a\rho^2}{2}|\boldsymbol\theta-\boldsymbol\omega|^2$ to the lattice rotation $\boldsymbol\omega=\frac12\nabla\times\mathbf u$, the rotor sector is

\begin{equation}
\dot{\mathbf L}=\frac{K_q\rho^2}{2}\nabla^2\boldsymbol\theta-K_a\rho^2(\boldsymbol\theta-\boldsymbol\omega),\qquad\dot{\boldsymbol\theta}=\frac{\mathbf L}{I}-\frac{\boldsymbol\theta}{\tau_\xi}.
\tag{13}\label{eq:13}
\end{equation}

The relaxation sits on the phase, not on the angular momentum, because that is what a disclination does: a line crossing a loop multiplies the holonomy by a group element and resets the phase without dissipating angular momentum. Equation~\eqref{eq:13} is the orientational counterpart of the relaxed Josephson relation $(\partial _{t}+ \Omega )\varphi _{I}=0$ of \cite{ref23}, with the translational Goldstone replaced by the rotor and the abelian Burgers charge by the $\widetilde H$ holonomy; in the dilute-torsion limit $1/\tau_\xi$ reduces to the dislocation-mediated form of Zippelius et al \cite{ref25}. Eliminating $\mathbf{L}$ in the decoupled limit (back-reaction on the acoustic branch neglected),

\begin{equation}
\omega^2+\frac{i\omega}{\tau_\xi}=\omega_0^2+v^2 k^2,\qquad v^2=\frac{K_q\rho^2}{2I},\quad\omega_0^2=\frac{K_a\rho^2}{I}.
\tag{14}\label{eq:14}
\end{equation}

Propagation requires $\omega_0^2+v^2k^2>1/(4\tau_\xi^2)$, and there are three regimes. With weak pinning, $\omega_0\tau_\xi<\frac12$ (rotator and plastic-crystal phases, or near $g_{\mathrm{c}}$ where $\rho $ is small), there is a finite onset $k_g^2=(1/(4\tau_\xi^2)-\omega_0^2)/v^2$, which for $\omega _{0}\to0$ is the k-gap of \cite{ref23} with $c_{T}\to v$ and $\tau \to \tau _{\xi }$. With strong pinning, $\omega_0\tau_\xi>\frac12$ (ordinary molecular crystals), the libron propagates at every $k$ with a frequency gap and uniform damping; the frequency gap has removed the k-gap. On the frozen glass side $\rho \to0$, so $v$ and $\omega _{0}$ vanish together and equation~\eqref{eq:14} collapses to $\omega (\omega +i/\tau _{\xi }) =0$: no propagating orientational mode at any wave vector, not a gap at finite $k_{g}$ but absence. So the theory contains a dispersion of the k-gap form, in a different sector, with a different field damped, and it disappears outright in the glass. That is the different spectrum the topology leads to. The frozen holonomy itself does not dephase a propagating orientational excitation; it scatters it, as a static non-abelian flux disorder on the motif network, which is the physical content of $M_{\mathrm{top}}$ and the reason the separation of scales behind equation~\eqref{eq:3} and the separation behind this section are the same one.

\section{Kubo reduction to a normalized mobility factor}

A boundary-spanning worldsheet event has an absolute transition rate

\begin{equation}
\Gamma_{\rm ws}=\Gamma_0\exp\left[-\frac{F_{\rm ws}^{\ddagger}}{k_BT}\right].
\tag{15}\label{eq:15}
\end{equation}

This rate is not a quasiparticle conductivity. It is the probability per vibrational relaxation time that a diffuson-scale energy packet samples a defect configuration that connects across the relevant boundary geometry. If the endpoint-free reference has rate $\Gamma ^{(0)}_{\mathrm{ws}}$ and barrier $F^{\ddagger }_{0}$, the topological factor used in transport is the normalized excess accessibility

\begin{equation}
M_{\rm top}(T,P)\equiv\frac{1-\exp[-\Gamma_{\rm ws}\tau_{\rm vib}]}{1-\exp[-\Gamma_{\rm ws}^{(0)}\tau_{\rm vib}]}.
\tag{16}\label{eq:16}
\end{equation}

Here $\tau _{\mathrm{vib}}$ is the characteristic lifetime of the vibrational packet or diffuson-band relaxation channel being gated by the slow defect configuration. The normalization is meaningful only when the reference and modified samples have the same vibrational baseline to the accuracy of the comparison. If the attempt rates differ appreciably, the prefactor ratio must be retained and cannot be hidden inside $E_{\mathrm{end}}$. In the rare-event regime, or more generally whenever the boundary modification changes the barrier more strongly than the attempt prefactor, this reduces to

\begin{equation}
\begin{aligned}M_{\rm top}(T,P)&\simeq\exp\left[-\frac{F_{\rm exc}^{\ddagger}(T,P)}{k_BT}\right],\\F_{\rm exc}^{\ddagger}&\equiv F_{\rm ws}^{\ddagger}-F_0^{\ddagger}\geq0.\end{aligned}
\tag{17}\label{eq:17}
\end{equation}

This is the central normalization. Smooth endpoint-free samples have $F^{\ddagger }_{\mathrm{exc}}=0$ and therefore $M_{\mathrm{top}}=1$. Boundary-pinned or deliberately boundary-modified samples have $F^{\ddagger }_{\mathrm{exc}}>0$ and therefore 0 $<M_{\mathrm{top}}<1$. Thus the bounded form assumes $F^{\ddagger }_{\mathrm{ws}}\geq F^{\ddagger }_{0}$ after baseline corrections. If this inequality fails, the sample is not testing endpoint suppression but a different transport baseline.

At the spectral level, the observable contribution controlled by topology is the second term of equation~\eqref{eq:5}. The scalar broad-band reduction is the second term of equation~\eqref{eq:6}. Equation~\eqref{eq:17} remains meaningful even if the endpoint-bound form in equation~\eqref{eq:1} fails: topology appears as an excess boundary-connectivity factor multiplying an independently computable diffuson conductivity. This is why the most decisive observable is a paired same-chemistry ratio comparing a smooth or large-grain reference to a deliberately rough/internal-boundary-rich sample, not an unconstrained fit of a single thermal-conductivity curve.

\section{Two-form language for disclination worldsheets}

A disclination line in three spatial dimensions has a two-dimensional history in Euclidean spacetime. The natural effective action therefore has the worldsheet form

\begin{equation}
S_\Sigma=\sigma_{\rm ws}\int_\Sigma d^2\xi\sqrt h+i\int_\Sigma B_{\mu\nu}\,d\Sigma^{\mu\nu}+S_{\rm end}.
\tag{18}\label{eq:18}
\end{equation}

The two-form field $B_{\mu \nu }$ is the long-wavelength field dual to the conserved defect current. The first term gives the area cost, the second term tracks the topological coupling, and $S_{\mathrm{end}}$ contains boundary endpoint physics. This formulation is useful because it separates three different ingredients that were previously conflated: the frozen bulk holonomy, the rearrangement barrier, and boundary endpoint binding.

More explicitly, a disclination worldsheet may be represented by the antisymmetric current

\begin{equation}
J_\Sigma^{\mu\nu}(x)=\int_\Sigma d\Sigma^{\mu\nu}(\xi)\,\delta^{(4)}[x-X(\xi)].
\tag{19}\label{eq:19}
\end{equation}

For a closed sheet, $\partial _{\mu }J^{\mu \nu }_{\Sigma }=0$. If the sheet terminates on a material boundary or internal interface,

\begin{equation}
\partial_\mu J_\Sigma^{\mu\nu}=j_{\rm end}^\nu,
\tag{20}\label{eq:20}
\end{equation}

where $j^{\nu }_{\mathrm{end}}$ is the endpoint current living on the boundary. Endpoint binding is therefore a boundary condition on the worldsheet current, not a modification of the ordinary heat-current operator.

The two-form structure is geometric: disclinations source curvature and dislocations source torsion in the Riemann--Cartan description \cite{ref6,ref29}, and the companion paper gives the dictionary against the displacement-field defects of \cite{ref22,ref23}. $B_{\mu \nu }$ couples to the worldsheet of the holonomy-rearranging event; the frustration field conjugate to orientational order is fixed by chemistry and packing, not by an external field.

For transport across a sample, a boundary-spanning worldsheet is the relevant rare event only if the microstructure actually creates a topological bottleneck for the vibrational channel. Its area scale $A^{*}$ is not universal. It depends on geometry, sample boundaries, grain structure, and whether the defect endpoints are absent, free, weakly pinned, or bound into pairs.

\section{Endpoint binding and the nested exponential}

The endpoint-bound mobility factor (equation~\eqref{eq:1}) requires one additional step beyond equation~\eqref{eq:17}; the appendix derives it from the defect-worldsheet action. Let $Q$ be the collective orientational coordinate controlling the boundary-reduced transmission event. A Gaussian rare-event estimate gives an absolute probability

\begin{equation}
P(Q^*)\propto\exp\left[-\frac{Q_*^2}{2\langle\delta Q^2\rangle_T}\right].
\tag{21}\label{eq:21}
\end{equation}

With ordinary equipartition,

\begin{equation}
\langle\delta Q^2\rangle_T\sim\frac{k_BT}{E_*},
\tag{22}\label{eq:22}
\end{equation}

where $E_{*}$ is the effective harmonic stiffness or rotor-inertia scale for the collective coordinate $Q$, this is only an ordinary activated rare-event factor. The transport mobility used here is the ratio of this probability to the endpoint-free reference probability.

A Vinokur-like nested form appears only if endpoint binding suppresses the relevant variance. In the electronic superinsulator, Vinokur and co-workers obtained a double-exponential resistance when the charge-soliton fluctuation variance is itself exponentially suppressed below the charge-binding transition \cite{ref12}. The broader confinement analogy traces to `t Hooft's order/disorder-parameter picture of confinement and to the later superinsulator mapping in which Cooper pairs are linearly bound into neutral mesons by electric strings in a monopole/vortex condensate \cite{ref13,ref14}. The present analogy is geometric and limited: the glass-side frozen holonomy can confine orientational endpoint motion by a barrier-bearing coherent sheet, the dual of the proliferated lines, whose endpoints are pinned by internal or external boundaries. Atomic clusters are not electric charges, and the string should not be described as a literal mass string; the intended object is a geometric defect worldsheet with an endpoint-binding scale.

The following variance law is the additional physical closure of the endpoint-bound model. It is not a consequence of topology alone. It states that the boundary coordinate is controlled by the thermally activated density of liberated endpoint configurations. If a microscopic model gives a power-law variance, a saturated variance, or a different activation law, the nested expression below must be replaced accordingly.

\begin{equation}
\frac{\langle\delta Q^2\rangle_T}{\langle\delta Q^2\rangle_0}\equiv\eta(T)=\exp\left[-\frac{E_{\rm end}}{2k_BT}\right].
\tag{23}\label{eq:23}
\end{equation}

Here $\langle \delta Q^{2}\rangle _{0}$ is the endpoint-free variance. In this convention the endpoint contribution is carried by the variance ratio itself. One should not also add a separate endpoint activation barrier to $F_{\rm ws}^{\ddagger}$ unless it describes a distinct physical process; otherwise the endpoint physics would be counted twice. Substituting equation~\eqref{eq:23} into the normalized ratio $P(Q^*)/P_0(Q^*)$ gives equation~\eqref{eq:1}. The subtraction of one is essential: it enforces the endpoint-free normalization $E_{\mathrm{end}}=0$ $\Rightarrow M_{\mathrm{top}}=1$. At low temperatures in a strongly endpoint-bound sample, exp$(E_{\mathrm{end}}/$2$k_{\mathrm{B}}T)\gg1$, equation~\eqref{eq:1} reduces to the simpler nested asymptote. Thus the double exponential is not the central law. It is a diagnostic limit of $M_{\mathrm{top}}$: nested behavior is equivalent to exponentially suppressed endpoint variance in the collective boundary coordinate.

In the scalar broad-band reduction, equation~\eqref{eq:1} multiplies only the second term of equation~\eqref{eq:6}; it is not a separate conductivity law. We use one convention throughout this manuscript: $E_{\mathrm{end}}$ is the energy to liberate a bound endpoint pair, so each endpoint contributes the scale $E_{\rm end}/2$. If a microscopic model or measurement reports a single-end liberation barrier $e_{\mathrm{end}}$, it should be converted to the present convention by setting $E_{\rm end}=2e_{\rm end}$.

In equation~\eqref{eq:1}, $\Delta _{\mathrm{eff}}$ is the endpoint-free spanning scale obtained after converting the bulk Gibbs landscape through the rearrangement barrier $\sigma _{\mathrm{ws}}$ of equation~\eqref{eq:8}. It is not the bare bulk Gibbs-barrier scale $\Delta G_{\mathrm{bulk}}$ itself. Because $\Delta _{\mathrm{eff}}$ and $E_{\mathrm{end}}$ enter a single excess mobility factor, they are jointly underdetermined if $\kappa_{\rm diff}$ is also fitted from the same curve. A decisive analysis must constrain $\kappa_{\rm diff}$ independently and extract $M_{\mathrm{top}}$ only in a temperature window where the baseline is defined.

Operationally, the parameters should be extracted in the following order. First determine the vibrational baseline from a smooth reference sample or from an independent Wigner/rWTE calculation. Second form the same-chemistry mobility ratio so that density, phase, and elastic changes cancel as much as possible. Third test the temperature dependence of the inferred variance ratio $\eta (T)$. Only if $\eta (T)$ is compatible with an activated endpoint-freezing form should $E_{\mathrm{end}}$ be assigned. A single conductivity curve cannot identify $\kappa _{\mathrm{diff}}$, $\Delta _{\mathrm{eff}}$, and $E_{\mathrm{end}}$ simultaneously.

\section{Combination with low-temperature glass physics}

At sufficiently low temperature, tunneling states and soft modes dominate many glasses \cite{ref16,ref17,ref18,ref19,ref20}. The topological mobility factor is not a replacement for those excitations. To avoid adding another phenomenological crossover parameter, we do not attempt a single all-temperature interpolation. Instead, this manuscript uses two separately controlled regimes: low-temperature tunneling/soft-mode models describe the rise and plateau, while the above-plateau Wigner/Allen--Feldman/rWTE baseline is used where diffuson transport is the appropriate description.

For vitreous silica the above-plateau validation is therefore the direct, parameter-free extraction

\begin{equation}
M_{\rm top}^{\rm SiO_2}(T)\simeq\frac{\kappa_{\rm exp}(T)}{\kappa_{\rm diff}^{\rm Wigner}(T)}.
\tag{24}\label{eq:24}
\end{equation}

For a smooth endpoint-free network glass, the prediction is $M_{\rm top}^{\rm SiO_2}(T)\simeq1$ within the combined uncertainty of experiment, digitization, and the rWTE calculation. No additional amplitude normalization or crossover function is introduced. If the ratio is displaced from unity by a nearly constant factor, that offset should be reported as a limitation of the experimental/computational comparison rather than absorbed into a new fit parameter.

\begin{figure}[htbp]\centering
\includegraphics[width=\linewidth]{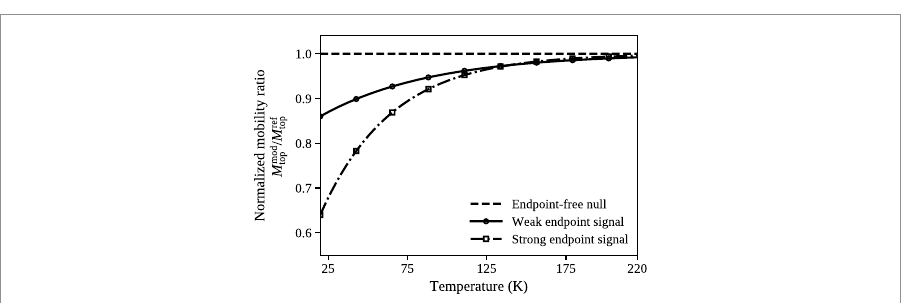}
\caption{Paired-ratio falsification diagnostic. The proposed observable is the thermal-conductivity ratio of a boundary-modified specimen to a smooth or large-grain reference of the same chemistry, phase, pressure, density, and measurement protocol. Once the independently constrained vibrational baseline cancels, the plotted quantity is the normalized mobility ratio $M_{\rm top}^{\rm mod}(T)/M_{\rm top}^{\rm ref}(T)$; for an endpoint-free reference this is approximately $M_{\rm top}^{\rm mod}(T)$. The null case remains near unity, whereas endpoint-bound specimens show a low-temperature downturn. The curves are schematic; a decisive test requires independent verification of boundary density, porosity, oxidation, phase purity, and impurity segregation.}
\label{fig:1}
\end{figure}

The Simoncelli--Mauri--Marzari 2023 rWTE data together with the new silica measurements reported with the 2025 PNAS work implement this null test \cite{ref10,ref11}. Numerical values for the 2025 silica points were kindly provided by M. Simoncelli following publication of \cite{ref11}. The 2025 points span 123.15--298.15 K and give $\kappa_{\rm exp}/\kappa_{\rm rWTE}=1.06$--$1.26$ after interpolation of the 2023 rWTE curve. Because several points lie modestly above the computed baseline, this ratio is not interpreted as a literal $M_{\mathrm{top}}>1$; it is instead a baseline consistency check. The important result for the present theory is the absence of endpoint-like activated curvature or low-temperature suppression in smooth vitreous silica; the proposed paired-ratio falsification criterion is summarized later in figure~\ref{fig:1}.

\begin{table}[htbp]\centering\small
\caption{Empirical status and falsification criteria for the boundary-endpoint mobility hypothesis. Each row specifies what can be inferred from the stated sample class and what would count as a meaningful test. The endpoint mechanism is not validated by fitting a single thermal-conductivity curve; it requires a same-chemistry, same-phase boundary-density comparison against an independently constrained Wigner/rWTE or diffuson baseline.}\label{tab:2}
\begin{tabularx}{\linewidth}{@{}>{\raggedright\arraybackslash}p{.22\linewidth}XX@{}}\toprule
Case & Readout & Interpretation\\\midrule
Smooth vitreous SiO$_2$ & $E_{\rm end}\simeq0$, $M_{\rm top}\simeq1$ against an independent Wigner/rWTE baseline. & Required null case. A large endpoint scale in smooth network silica would count against the model.\\
Porous/rough silica controls \cite{ref15} & Reduced $\kappa$ may arise from porosity, elastic mismatch, surface scattering, or effective-medium response. & Control only. A lower conductivity by itself is not evidence for topological endpoint pinning.\\
Cyclohexanol Glassy I \cite{ref21} & Orientational-glass baseline, but no independent diffuson baseline and no matched boundary-modified specimen. & Useful context only. Do not extract $E_{\rm end}$ or $M_{\rm top}$ from this single data set.\\
Matched orientational solid/glass pair & Smooth reference: $E_{\rm end}\simeq0$. Boundary-rich variant: $E_{\rm end}>0$ and $M_{\rm top}^{\rm mod}/M_{\rm top}^{\rm ref}$ decreases as $T$ decreases as in figure~\ref{fig:1}. & Decisive test. A reproducible downturn supports the endpoint hypothesis; a clean flat ratio falsifies it for that material class.\\\bottomrule
\end{tabularx}\end{table}

\section{Existing data: constraints, not proof}

Table~\ref{tab:2} is intentionally blunt: one null check, one non-test, one warning, and one decisive experiment.

\textit{Smooth network-glass baseline.} Vitreous silica is the clean null case. Against an independent rWTE/Wigner baseline it should give $E_{\mathrm{end}}\simeq0$ and $M_{\mathrm{top}}\simeq1$. A large endpoint scale in smooth silica would be a failure, not a discovery.

\textit{Orientational-glass baseline and missing boundary test.} Cyclohexanol Glassy I is retained only as an orientational-glass baseline \cite{ref21}. It is not validating evidence because it lacks both an independent diffuson baseline and a matched boundary-modified specimen. The decisive test is a processable orientational solid or glass with verified smooth-reference and clean boundary-rich variants.

\section{Evaluating \texorpdfstring{$M_{\rm top}$}{Mtop} in harmonic simulations}

The Allen--Feldman diffusivities that enter equation~\eqref{eq:4} are routinely computed from the harmonic eigenmodes of a simulated glass \cite{ref7,ref28}. In a homogeneous periodic cell $M_{\mathrm{top}}=1$ by construction, so the gate is invisible to a standard calculation; it appears only when an internal boundary is built in. The recipe is the computational version of the paired ratio. Compute $D_{\mathrm{diff}}(\omega )$ for a smooth reference cell and for a cell of identical chemistry, density and phase that contains a clean internal orientational boundary; then $M_{\rm top}(\omega)=D_{\rm diff}^{\rm mod}(\omega)/D_{\rm diff}^{\rm ref}(\omega)$ and $M_{\mathrm{top}}(T)$ follows from equation~\eqref{eq:5}. Before assigning $E_{\mathrm{end}}$, test the inferred $\eta (T)$ for the activated form of equation~\eqref{eq:23}; if it is not activated, equation~\eqref{eq:A21} applies and $E_{\mathrm{end}}$ is not a parameter of that system. The same simulation gives the holonomy autocorrelation of the companion paper and hence $\Gamma _{\mathrm{ws}}$, which fixes $\Delta _{\mathrm{eff}}$ independently of the conductivity.

\section{Falsification experiments}

The theory makes four experimentally distinct statements.

\textit{Silica null test.} A smooth homogeneous network glass should not require a large endpoint scale. A robust extraction of $E_{\mathrm{end}}\gg0$ in vitreous silica, after comparison with an independently computed Wigner/rWTE baseline, would count against the boundary-endpoint interpretation.

\textit{Controlled plastic-crystal boundary test.} The decisive experiment is not generic comminution of any glass. It is a same-chemistry orientational solid or plastic crystal in which the grain-boundary density can be varied while porosity, oxidation, impurity segregation, and phase conversion are independently checked. The direct observable is a paired ratio at fixed chemistry, phase, pressure, density, and measurement protocol,

\begin{equation}
\frac{\kappa_{\rm boundary\ modified}(T)}{\kappa_{\rm reference}(T)}\simeq\frac{M_{\rm top}^{\rm boundary\ modified}(T)}{M_{\rm top}^{\rm reference}(T)}.
\tag{25}\label{eq:25}
\end{equation}

The falsification criterion is simple: at fixed chemistry and phase, a verified increase in clean internal orientational-boundary density should produce a reproducible suppression of the normalized mobility ratio. A null result in a material otherwise expected to be boundary-active would falsify the endpoint-pinning interpretation for that material class.

\textit{Near-critical crossover.} Materials close to the quantum crystal--glass competition should not be forced into equation~\eqref{eq:1}. Near $g_{c}$, quantum fluctuations renormalize $\Delta _{\mathrm{eff}}$ and enlarge $\xi _{\mathrm{def}}$, so the signature should be a broadened crossover between coherent, diffuson-like, and localized endpoint-bound transport. Such a crossover would support the phase-structure logic; absence of the endpoint-bound asymptote in a smooth or near-critical material is not by itself a contradiction.

\textit{Libron onset in weakly pinned orientational solids.} Equation~\eqref{eq:14} predicts that in plastic crystals and orientational glasses with weak crystal-field pinning the libron branch has a finite-wave-vector onset $k_g^2=(1/(4\tau_\xi^2)-\omega_0^2)/v^2$, shrinking as the pinning grows and vanishing at $\omega_0\tau_\xi=\frac12$. It is accessible by inelastic neutron and Raman scattering, and it is specific to the orientational construction.

\textit{Plasticity and yielding (outlook).} Neither manuscript treats plasticity. What the construction implies is this. An isolated disclination cannot move on its own \cite{ref5}, so strain-driven multiplication of defects proceeds through dislocations, bound disclination dipoles, in the torsion sector; dislocations of opposite Burgers vector attract and annihilate; and the aggregation of displacement-field defects into shear bands found in the simulations of \cite{ref22,ref24} is the torsion-sector process the present theory would expect. A quantitative comparison with those simulations is future work.

\section{Conclusion}

This paper reduces the transport claim of the quaternionic glass theory to a bounded mobility factor multiplying an independently defined vibrational baseline. The most general statement is the normalized separation in equation~\eqref{eq:5}; the scalar form in equation~\eqref{eq:6} applies only when endpoint binding acts as a broad low-frequency bottleneck. Equation~\eqref{eq:1} is therefore a conditional endpoint-bound asymptote, not a separate conductivity law. The normalization ensures $M_{\mathrm{top}}\simeq1$ for endpoint-free smooth glasses. The companion thermodynamic manuscript supplies the Gibbs landscape, $\xi _{\mathrm{def}}$, and $\sigma _{\mathrm{ws}}$; the present manuscript defines $\Delta _{\mathrm{eff}}$ as the transport-spanning scale generated by the rearrangement barrier and $E_{\mathrm{end}}$ as an endpoint scale associated with boundary conditions. The orientational sector has a libron spectrum with a crystal-field gap and a phase-relaxation rate set by fluctuating disclinations; it reduces to the k-gap of the displacement-field theory only for weak pinning and is absent in the frozen glass. The baseline heat-current sector remains the Wigner/rWTE or Allen--Feldman/diffuson sector. Near $g_{\mathrm{c}}$, quantum fluctuations can renormalize barriers and broaden crossovers, so near-critical curves should not be overfit by the endpoint-bound asymptote.

The current empirical situation is informative but inconclusive. Smooth null cases include silica. Orientational-glass examples exist, with cyclohexanol Glassy I providing one published as-prepared baseline, although it is not necessarily the best practical test material. What is still missing is a controlled boundary-density comparison between smooth/large-grain and boundary-rich specimens of the same chemistry and phase. Without such a paired test, this theory should be viewed as a falsifiable boundary-mobility hypothesis and not as a general law for glass heat conduction.

\section*{Data availability and provenance}

No new experiments were performed for this study. The silica comparison uses published Wigner/rWTE results from Simoncelli et al \cite{ref10} together with the silica measurements reported in the 2025 PNAS study of Simoncelli et al \cite{ref11}. Numerical values for the silica comparison were kindly provided by M. Simoncelli following publication of that work, with permission to report the data and cite the PNAS paper. The cyclohexanol discussion is based on the published thermal-conductivity study cited in \cite{ref21}. No third-party raw numerical files are redistributed.

Plotting script for Fig. 1 available at \url{https://doi.org/10.1088/1361-648X/aec4b1/data1}.

\section*{Author contributions}

\noindent\textbf{Caroline Gorham Holden} (\href{https://orcid.org/0000-0002-9135-1003}{ORCID 0000-0002-9135-1003})\\
Conceptualization (equal), Formal analysis (equal), Investigation (equal), Writing -- original draft (equal), Writing -- review \& editing (equal)

\noindent\textbf{Ahmed Farag Ali} (\href{https://orcid.org/0000-0001-8944-6356}{ORCID 0000-0001-8944-6356})\\
Conceptualization (equal), Investigation (equal), Writing -- original draft (equal), Writing -- review \& editing (equal)

\appendix
\section{Self-contained derivation of \texorpdfstring{$M_{\rm top}$}{Mtop} from the defect-worldsheet action}

This appendix gives the derivation used in the main text. No electronic-superinsulator analogy is assumed. The inputs are: (i) the quaternionic defect fields of the thermodynamic theory, (ii) disclination worldsheets in $(3+1)$-dimensional Euclidean spacetime, and (iii) endpoint statistics on internal or external boundaries. The key distinction is between the absolute probability of a spanning event and the normalized excess mobility relative to an endpoint-free reference.

\subsection{Domain-wall reduction of the Gibbs functional}

The companion thermodynamic theory \cite{ref2} defines a coarse-grained Gibbs density $V(\rho ,\Phi ;T,P,g)$ for the orientational coherence amplitude $\rho $ and the frozen-holonomy order parameter $\Phi $. In the glass basin the local equilibrium is $(0,\Phi_G)$. A boundary-spanning defect event does not use the bare bulk barrier directly. It first forms a domain wall in the $(\rho ,\Phi )$ field space. For a path $\Gamma $ from the glass basin to the lowest relevant saddle, with arclength coordinate $\ell $, the one-dimensional wall functional is

\begin{equation}
F_\Gamma=\int dx\left[\frac{K_{\rm eff}(\ell)}2\left(\frac{d\ell}{dx}\right)^2+V(\ell)-V(0,\Phi_G)\right].
\tag{A1}\label{eq:A1}
\end{equation}

The static saddle has the first integral

\begin{equation}
\frac{K_{\rm eff}(\ell)}2\left(\frac{d\ell}{dx}\right)^2=V(\ell)-V(0,\Phi_G),
\tag{A2}\label{eq:A2}
\end{equation}

so the wall action per unit area is

\begin{equation}
\sigma_{\rm ws}=\min_\Gamma\int_\Gamma d\ell\,\sqrt{2K_{\rm eff}(\ell)[V(\ell)-V(0,\Phi_G)]}.
\tag{A3}\label{eq:A3}
\end{equation}

This is the explicit conversion from the bulk Gibbs landscape to the worldsheet theory. The bulk basin barrier and the worldsheet activation barrier are related but not identical: the bulk landscape fixes the wall action $\sigma _{\mathrm{ws}}$, the rearrangement barrier, and the spanning geometry converts it into an activation free energy.

For a critical spanning sheet of area $A^{*}$ and configurational entropy $S^{*}_{\mathrm{ws}}$,

\begin{equation}
F_{\rm ws}^{\ddagger}=\sigma_{\rm ws}A^*-TS_{\rm ws}^*+F_{\partial\Sigma}^{\ddagger}.
\tag{A4}\label{eq:A4}
\end{equation}

Here $F^{\ddagger }_{\mathrm{ws}}$ is the absolute activation free energy of the critical boundary-spanning worldsheet, including the area cost, configurational entropy, and any endpoint contribution. The endpoint term $F^{\ddagger }_{\partial \Sigma }$ is zero in an endpoint-free reference and positive when clean internal boundaries or grain interfaces bind the sheet endpoints. For the nested-variance derivation in section A.3 below, endpoint physics is placed in the variance suppression rather than in an additional additive barrier. If $F^{\ddagger }_{\partial \Sigma }$ is retained as a separate additive endpoint cost, it must be excluded from the variance factor to avoid double counting. The absolute rare-event probability is proportional to

\begin{equation}
P_{\rm abs}=\exp[-F_{\rm ws}^{\ddagger}/(k_BT)].
\tag{A5}\label{eq:A5}
\end{equation}

The transport factor used in the main text is the normalized excess mobility

\begin{equation}
M_{\rm top}\equiv\frac{P_{\rm abs}}{P_0}=\exp[-F_{\rm exc}^{\ddagger}/(k_BT)],\qquad F_{\rm exc}^{\ddagger}=F_{\rm ws}^{\ddagger}-F_0^{\ddagger}.
\tag{A6}\label{eq:A6}
\end{equation}

This normalization makes a smooth endpoint-free glass reduce to the Wigner/Allen--Feldman baseline.

\subsection{Boundary collective coordinate}

The nested exponential appears only after reducing the endpoint sector to its soft collective coordinate. Let $X$ measure the boundary orientational displacement that allows a spanning sheet to connect the two thermal reservoirs. The quadratic boundary action is

\begin{equation}
F_\partial[X]=\frac12 K_{\rm end}(T)X^2.
\tag{A7}\label{eq:A7}
\end{equation}

Here $K_{\mathrm{end}}(T)$ is the effective harmonic stiffness of the endpoint collective coordinate; the endpoint-free value $K_{0}$ is introduced below. The boundary partition function is Gaussian,

\begin{equation}
Z_\partial=\int dX\,\exp[-K_{\rm end}(T)X^2/(2k_BT)],
\tag{A8}\label{eq:A8}
\end{equation}

which gives

\begin{equation}
\langle\delta X^2\rangle=\frac{k_BT}{K_{\rm end}(T)}.
\tag{A9}\label{eq:A9}
\end{equation}

A spanning event requires a fluctuation $X^{*}$, so the rare-event part of the Kubo correlator contains

\begin{equation}
P(X^*)\propto\exp\left[-\frac{(X^*)^2}{2\langle\delta X^2\rangle}\right].
\tag{A10}\label{eq:A10}
\end{equation}

Define the endpoint-free scale by

\begin{equation}
\frac{\Delta_{\rm eff}}{k_BT}\equiv\frac{(X^*)^2}{2\langle\delta X^2\rangle_0},
\tag{A11}\label{eq:A11}
\end{equation}

where $\langle \delta X^{2}\rangle _{0}=k_{\mathrm{B}}T/K_{0}$ is the variance when endpoints are not bound. In this notation $\Delta _{\mathrm{eff}}$ is the endpoint-free spanning scale obtained from the domain-wall action in equation~\eqref{eq:A3}, not an independently fitted bulk free-energy difference. At the scaling level, $\Delta _{\mathrm{eff}}$ is controlled by $\sigma _{\mathrm{ws}}A^{*}$after subtracting the endpoint-free reference entropy contribution, with $A^{*}$estimated from the appropriate boundary geometry rather than from the total sample area.

\subsection{Endpoint-pair statistics and variance suppression}

Throughout this manuscript $E_{\mathrm{end}}$ denotes the energy to liberate a bound endpoint pair. The active single-end liberation scale is therefore $E_{\rm end}/2$. For dilute bound endpoint pairs, the fraction of boundary configurations that supply an active end is

\begin{equation}
p_{\rm end}(T)\simeq\exp[-E_{\rm end}/(2k_BT)].
\tag{A12}\label{eq:A12}
\end{equation}

This step can be stated more physically in terms of active boundary patches. Suppose that an endpoint-free boundary has $N_{0}$ statistically independent patches contributing to the soft coordinate variance, while endpoint binding leaves only

\begin{equation}
N_{\rm act}(T)=N_0p_{\rm end}(T)
\tag{A13}\label{eq:A13}
\end{equation}

active patches on the time scale of the thermal measurement. For independent patches, the accessible variance is proportional to $N_{\mathrm{act}}/N_{0}$. Hence

\begin{equation}
\eta(T)\equiv\frac{\langle\delta X^2\rangle}{\langle\delta X^2\rangle_0}=p_{\rm end}(T)=\exp[-E_{\rm end}/(2k_BT)].
\tag{A14}\label{eq:A14}
\end{equation}

Equivalently, one may represent the same suppression by an effective harmonic stiffness $K_{\mathrm{end}}$ $(T) =K_{0}/\eta (T)$. This is a coarse-grained endpoint-freezing closure, not a theorem for every rough boundary. The convention is fixed here to avoid ambiguity: $E_{\mathrm{end}}$ is a pair-liberation energy. If a microscopic calculation instead supplies a single-end barrier, the factor of two must be removed.

The absolute probability is

\begin{equation}
P(X^*)\propto\exp\left[-\frac{\Delta_{\rm eff}}{k_BT}\frac1{\eta(T)}\right],
\tag{A15}\label{eq:A15}
\end{equation}

whereas the endpoint-free reference probability is

\begin{equation}
P_0(X^*)\propto\exp\left[-\frac{\Delta_{\rm eff}}{k_BT}\right].
\tag{A16}\label{eq:A16}
\end{equation}

Therefore the normalized topological mobility is

\begin{equation}
M_{\rm top}(T)=\frac{P(X^*)}{P_0(X^*)}=\exp\left[-\frac{\Delta_{\rm eff}}{k_BT}\left(\frac1{\eta(T)}-1\right)\right],
\tag{A17}\label{eq:A17}
\end{equation}

and substituting equation~\eqref{eq:A14} gives

\begin{equation}
M_{\rm top}(T)=\exp\left[-\frac{\Delta_{\rm eff}}{k_BT}\left\{\exp\left(\frac{E_{\rm end}}{2k_BT}\right)-1\right\}\right].
\tag{A18}\label{eq:A18}
\end{equation}

Equation~\eqref{eq:A18} is the normalized nested form. In the strongly endpoint-bound, low-temperature limit the $-$1 is negligible and the simpler double-exponential asymptote is recovered.

\subsection{Validity conditions and negative test}

Do not fit the nested law first; first ask what the endpoint variance ratio $\eta (T)$ does. The nested exponential appears only if endpoints become exponentially frozen. No endpoint pinning:

\begin{equation}
\eta(T)=1\quad\Rightarrow\quad M_{\rm top}(T)=1.
\tag{A19}\label{eq:A19}
\end{equation}

Pinned endpoints:

\begin{equation}
\eta(T)=\exp[-E_{\rm end}/(2k_BT)]\quad\Rightarrow\quad\text{use the nested law, Eq.~(A18).}
\tag{A20}\label{eq:A20}
\end{equation}

Negative test:

\begin{equation}
\eta(T)\not\propto e^{-\mathrm{const}/T}\quad\Rightarrow\quad\text{no nested exponential; do not fit }E_{\rm end}.
\tag{A21}\label{eq:A21}
\end{equation}

In practice, equation~\eqref{eq:A21} includes any power-law $\eta (T)$, any smooth crossover, and any saturation to a nonzero floor. Those cases may still have a weak topological correction, but they fail the endpoint-confinement claim in that sample and temperature window. The nested law is therefore a conditional endpoint-binding limit, not a universal law of amorphous thermal transport. Smooth network glasses should fall in the endpoint-free or weak-endpoint limit. The decisive experiment is a paired same-chemistry boundary-density test comparing smooth/large-grain and rough/internal-boundary-rich specimens in a processable plastic crystal or orientational glass; cyclohexanol Glassy I is a useful conceptual baseline, but it is not assumed to be the best practical implementation.

\end{document}